\documentclass[pdflatex,sn-mathphys-ay]{sn-jnl}

\usepackage{graphicx}
\makeatletter
\@ifundefined{Gread@transgrouptrue}{}{\let\Gread@transgrouptrue\Gread@transgroupfalse}
\makeatother
\usepackage{multirow}
\usepackage{amsmath,amssymb,amsfonts}
\usepackage{amsthm}
\usepackage{mathrsfs}
\usepackage[title]{appendix}
\usepackage{xcolor}
\usepackage{textcomp}
\usepackage{manyfoot}
\usepackage{booktabs}

\usepackage{subcaption}
\usepackage{tabularx}
\usepackage{placeins}

\theoremstyle{thmstyleone}

\theoremstyle{thmstyletwo}

\theoremstyle{thmstylethree}

\begin{document}

\title[Predicting ESG scores from economic factors: A cross-market analysis]{Predicting ESG scores from economic factors: A cross-market analysis}

\author*[1]{\fnm{Alessandro} \sur{Fulci}}\email{alessandro.fulci@unitn.it}
\author[2]{\fnm{Veronica} \sur{Vinciotti}}\email{veronica.vinciotti@unitn.it}

\affil[1]{\orgdiv{Department of Economics and Management}, \orgname{University of Trento}, \orgaddress{\street{Via Inama, 5}, \city{Trento}, \postcode{38122},  \country{Italy}}}

\affil[2]{\orgdiv{Department of Mathematics}, \orgname{University of Trento}, \orgaddress{\street{Via Sommarive, 14}, \city{Povo}, \postcode{38123},  \country{Italy}}}

\abstract{
ESG ratings are widely used by investors and regulators. Yet it is unclear how tightly they are associated with observable firm characteristics and whether this anchoring is stable across markets and across the E, S and G pillars. We study the empirical scoring function behind LSEG ESG ratings using firms from five major equity indices: STOXX Europe~600, S\&P~500, CSI~300, Refinitiv Brazil Price Return Index and JALSH. We use random forests to predict overall and pillar scores from a common set of 17 financial-statement, market and sector variables. We evaluate predictive performance by cross-validation and investigate the contribution of each predictor to the score via variable-importance measures and Shapley values. We find that environmental is the most predictable pillar, while governance is the least predictable on average. Firm size is an important predictor in most markets, while the relative importance of other financial, market and sector characteristics varies across regions. These differences call for caution in cross-market screening and benchmarking of ESG scores.

}


\maketitle

\section{Introduction}
\label{sec:intro}

Environmental, Social and Governance (ESG) scores have become a core input in the decisions of regulators, institutional investors and corporate managers. They are routinely used to screen portfolios, design sustainability-linked products and assess firms' exposure to climate and social risks. While the roots of sustainable investing lie in ethically motivated exclusion strategies \citep{Roncalli2026}, the modern ESG paradigm---shaped in the early 2000s by the UN's ``Who Cares Wins'' initiative \citep{GlobalCompact2004} and the Principles for Responsible Investment \citep{UNPRI2006}---frames ESG factors as drivers of long-term value and risk management. The market supported by these metrics is substantial: sustainable investments within the regulated fund market have reached \$16.7 trillion, accounting for 27\% of the global fund market compared with just 3\% in 2018 \citep{GSIA2024}, while the ESG data and rating industry itself is valued at over \$10 billion annually \citep{Mordor2025} and is dominated by a small number of large providers---MSCI, LSEG, Sustainalytics and S\&P Global---covering thousands of listed and private firms worldwide.

Despite their widespread adoption, the release of ESG ratings relies on proprietary methodologies. Each provider defines its own taxonomy, selects hundreds of underlying indicators, decides how to treat missing disclosures and assigns subjective weights when aggregating the E, S and G pillars into a composite score. There is consequently limited consensus on what these scores ultimately measure and on how tightly they are anchored to observable firm characteristics, especially outside the heavily studied European and U.S.\ markets. This paper fills this gap by studying how well ESG scores can be predicted from observable firm characteristics and whether the predictive relationships differ across markets and across the E, S and G pillars. In other words, when the same financial and market information---profitability, leverage, investment, ownership structure, valuation, and risk---is observed in different markets, we ask whether the dominant predictors of the ESG scores remain stable across markets and pillars.

The question has two empirical implications. If ESG ratings are related to public firm observables, a suitable statistical learning procedure such as random forests should reduce within-market cross-validated prediction error relative to a mean-score benchmark. If these relationships vary across markets and pillars, predictive performance and the leading predictors should differ across the corresponding models.  For investors and practitioners, such variation matters when interpreting ESG scores in cross-market screening and benchmarking. Throughout, we treat ESG ratings as outcomes to be explained rather than as ground-truth measures of sustainability: the object of interest is the prediction of these scores from a compact set of observable firm characteristics and how this mapping differs across markets and pillars.

Our work is closely related to the literature that applies statistical learning to predict ESG ratings from firm-level data. \citet{DAmato2021,DAmato2022} consider STOXX Europe~600 firms and show that tree-based methods outperform linear specifications and uncover relevant nonlinearities between standard financial characteristics and ESG outcomes. Other studies achieve high accuracy largely by conditioning on past ESG information: prior-year ESG scores dominate the feature rankings in \citet{Chowdhury2023}, past grades alone accurately predict future ESG performance on the Turkish sustainability index \citep{Taskin2025}, while \citet{Cini2025} reach 80\% classification accuracy on STOXX Europe~600 firms once lagged ratings are included among the predictors. \citet{DelVitto2023} estimate separate models for U.S., European and Chinese firms, but use the provider's granular ESG sub-indicators as inputs, effectively reconstructing the aggregation rule rather than asking how much of a rating is recoverable from external firm information. A recent systematic review identifies explainability as a central bottleneck for credible practical and regulatory use \citep{Seow2025}. Three limitations of this literature motivate our design. Firstly, no study systematically compares the ESG scoring function across markets, since datasets are either from a single region, or pooled globally, or estimated region-by-region without a systematic comparison. Secondly, predictive power is often inflated by the inclusion of past ESG scores or provider-supplied sub-indicators among the predictors. Thirdly, emerging markets outside China remain largely unexplored.

We assemble a harmonized cross-sectional dataset of LSEG overall and pillar ESG scores for constituents of five major equity indices: STOXX Europe~600 (Europe), S\&P~500 (United States), CSI~300 (China), Refinitiv Brazil Price Return Index (Brazil) and JALSH (South Africa). We estimate, market by market, random forest models that use a core set of common financial-statement, market and sector predictors. This set of $17$ features is intentionally restrictive: past ESG scores and provider-supplied sub-indicators are excluded, so that the learned mappings reflect only non-ESG firm information. We evaluate the models using five-fold cross-validation and interpret the fitted forests through impurity-based variable importance and Shapley values in order to identify commonalities and differences in the estimated predictive relationships across regions and pillars. This leads to a unified cross-market and cross-pillar benchmark of what is learnable from standard firm observables under a common modeling and data-treatment protocol.

\section{Methodology}\label{sec:method}
Following similar works in the literature \citep{DAmato2021}, we expect nonlinearities in the dependence between ESG scores and firm characteristics. Thus, we opt for flexible tree-based models for the prediction of ESG scores from firm characteristics. In the next section~\ref{subsec:setup} we briefly outline the random forest models. In the following section~\ref{subsec:interp}, we instead present the tools that will be used to measure variable importance and contribution to the prediction.

\subsection{Random forest}\label{subsec:setup}

For each firm $i=1,\dots,n$ in a given market, we observe an ESG outcome $Y_i$. This can be the overall score or one of the E, S and G pillar scores. Let $\mathbf{X}_i$ be the vector of financial, market and sector characteristics. We consider the following underlying model
\begin{equation}
Y_i = f(\mathbf{X}_i) + \varepsilon_i, \qquad \mathbb{E}[\varepsilon_i \mid \mathbf{X}_i]=0.
\label{eq:model}
\end{equation}
We estimate $f$ with random forest regression in order to account for nonlinearities and interactions among predictors  \citep{Breiman2001,ISLR2021}. In particular, a random forest averages the predictions of $B$ regression trees, each grown on a bootstrap resample of the training data and with a random subset of $m$ predictors drawn at every split of each tree. These two randomization devices decorrelate the trees and improve generalization. The model settings and validation procedure are described in Section~\ref{subsec:protocol}. We denote by $\hat f$ the fitted random forest.

\subsection{Interpretability tools of variable importance}\label{subsec:interp}

We compute the importance of each predictor by aggregating the reduction in within-node squared-error impurity each time that predictor is used to split a node in any tree in the forest \citep{Breiman2001,ISLR2021}. For readability, we report variable importance as a percentage out of the total across predictors. 

These shares are used to rank predictors within each model but they do not indicate the direction of their associations. For this reason, we complement these importance measures with Shapley values \citep{Shapley1953}. For an observation $\mathbf{x}$, the values $\{\phi_j(\mathbf{x})\}_{j=1}^p$ additively decompose the prediction around a baseline, i.e.,
\begin{equation}
\hat f(\mathbf{x})
\;=\;
\mathbb{E}\!\left[\hat f(\mathbf{X})\right]
+
\sum_{j=1}^{p} \phi_j(\mathbf{x}),
\label{eq:shap_decomp}
\end{equation}
where the expectation is taken with respect to a background distribution for $\mathbf{X}$ (see \citet{Molnar2020} for details). Exact computation requires averaging marginal contributions over all feature orderings, which is computationally prohibitive as $p$ grows. We therefore use the Monte Carlo approximation of \citet{Strumbelj2014}. 

\section{Data and empirical strategy}\label{sec:data}
In this section, we discuss the data that will be used, both in terms of ESG scores (section~\ref{subsec:scores}) and the firm characteristics that will be used as predictors (section~\ref{subsec:predictors}). Finally, in section~\ref{subsec:protocol}, we discuss the empirical choices in the fitting of the random forest models to these data.

\subsection{LSEG ESG scores}\label{subsec:scores}

We consider the overall and pillar-level ESG scores provided by LSEG \citep{LSEG2024}. In particular, using the October 2024 scoring methodology, LSEG collects more than $870$ company-level ESG measures and selects $186$ of them for the scoring process. These measures feed into $10$ category scores, which are aggregated into the Environmental (E), Social (S) and Governance (G) pillars and into an overall ESG score. The environmental and social categories are benchmarked against industry peers, while the governance categories are benchmarked against firms in the same country of incorporation. The weights of the environmental and social categories vary by industry, while the governance category weights are fixed across industries. Thus, the three pillars do not have universal weights in the overall score \citep[pp.~8, 14--15]{LSEG2024}. Scores are expressed on a continuous 0--100 scale (with an equivalent letter-grade representation from $\text{D}^{-}$ to $\text{A}^{+}$), where higher values indicate better relative ESG performance and a greater degree of transparency in public ESG reporting.

\begin{figure}
    \centering
    \begin{subfigure}[t]{0.49\linewidth}
        \centering
        \includegraphics[width=\linewidth]{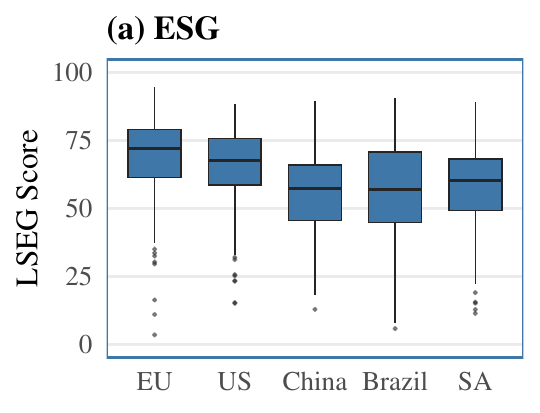}
        \phantomsubcaption
        \label{fig:esg_distribution}
    \end{subfigure}\hfill
    \begin{subfigure}[t]{0.49\linewidth}
        \centering
        \includegraphics[width=\linewidth]{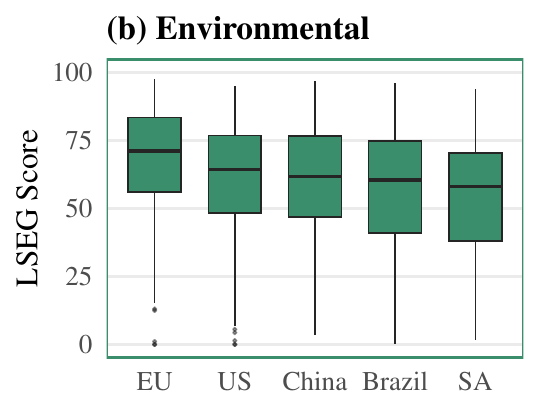}
        \phantomsubcaption
        \label{fig:environmental_distribution}
    \end{subfigure}

    \medskip
    \begin{subfigure}[t]{0.49\linewidth}
        \centering
        \includegraphics[width=\linewidth]{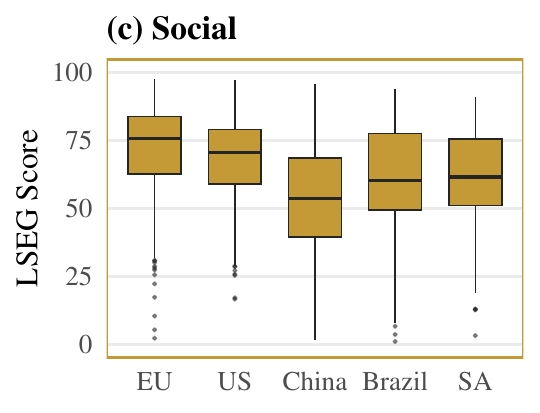}
        \phantomsubcaption
        \label{fig:social_distribution}
    \end{subfigure}\hfill
    \begin{subfigure}[t]{0.49\linewidth}
        \centering
        \includegraphics[width=\linewidth]{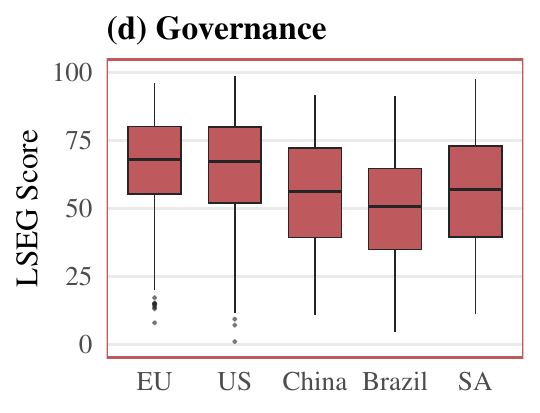}
        \phantomsubcaption
        \label{fig:governance_distribution}
    \end{subfigure}
    \caption{Distribution of (a) the overall ESG score  and (b)-(d) the E, S, G pillar scores, respectively, split by  Europe (EU), United States (US), China, Brazil and South Africa (SA).  Boxes show the interquartile range and median; whiskers reach the most extreme values within 1.5 interquartile ranges, and outliers are shown as points.}
    \label{fig:esg_distributions}
\end{figure}

We extract the latest available overall and pillar scores  as of September~17,~2025  for constituents of five major equity indices: STOXX Europe~600 (Europe), S\&P 500 (United States), CSI 300 (China), Refinitiv Brazil Price Return Index (Brazil) and JALSH (South
Africa). We treat these data as a cross-sectional snapshot of provider ratings at that date. Retaining the firms with non-missing values across all four scores leads to 1{,}637 firms out of the total 1{,}688 constituents for the five indices. Figure~\ref{fig:esg_distributions} compares score distributions across the five regions, while Table~\ref{tab:desc_stats} in \autoref{app:desc} reports the corresponding summary statistics. 
The results generally show heterogeneity across markets and pillars. Europe and the United States tend to score higher than the other regions, particularly in the social pillar. Governance has the lowest average score in Brazil, whereas environmental has the lowest in South Africa. These differences may be driven both by distinct firm characteristics across regions and by variations in the magnitude—or impact—of shared characteristics. The investigation of this aspect is a central question of the paper.

\subsection{Firm-level predictors}\label{subsec:predictors}

We pair the scores with a parsimonious set of firm characteristics commonly used in empirical corporate finance and asset pricing. These are retrieved from LSEG Workspace on the same date. In particular, we consider $17$ variables that are observed in at least 50\% of firms in each region. 
Table~\ref{tab:predictors} lists these predictors grouped by economic dimension: sector membership, profitability, liquidity, payout policy, investment, operational efficiency, ownership and scale, capital structure, solvency, market valuation, market risk and listing history. Detailed variable definitions are provided in \autoref{app:variables}.

\begin{table}
\caption{The firm-level predictors used in each regional random forest model, grouped by economic dimension.}
\label{tab:predictors}
\begin{tabularx}{\textwidth}{@{}l >{\raggedright\arraybackslash}X@{}}
\toprule
\textbf{Category} & \textbf{Variables} \\
\midrule
Sector & GICS primary sector \\
Profitability & EBITDA margin (\% of revenues); pretax ROA (\% of total assets) \\
Liquidity & Current ratio \\
Payout policy & Dividend yield (\% of share price); dividend payout ratio \\
Investment & Reinvestment rate \\
Operational efficiency & Asset turnover \\
Ownership and scale & Free float; number of employees \\
Capital structure & Debt to capital ratio \\
Solvency & Interest coverage ratio \\
Market valuation & Price to earnings ratio; price to book ratio \\
Market risk & Five-year market beta; 20-day return volatility \\
Listing history & Years since first trade (YSFT), computed as 2025 minus the first listing year \\
\botrule
\end{tabularx}
\end{table}

\subsection{Empirical protocol}\label{subsec:protocol}

Within each region, we impute the missing values of the predictors using multivariate imputation by chained equations (MICE) \citep{vanBuurenGroothuis2011}.

The imputed predictors in each of the five regions are used to predict the overall ESG scores and the three pillar scores. To this end, for each of the four outcomes and each region, we fit a random forest  using the \texttt{caret} \citep{Kuhn2008} and \texttt{ranger} \citep{Wright2017} packages in \textsf{R}. Each random forest uses $B=500$ trees and variance reduction as the criterion for splitting. Five-fold cross-validation (CV) evaluates all $m\in\{1,\ldots,17\}$ candidate predictors per split and minimum terminal-node sizes $s\in\{2,4,6,8,10\}$. We select the combination with the lowest CV error, save its held-out predictions and refit the optimal random forest on the full regional sample for calculation of variable importance measures.

We assess the predictive performance of each model by comparing the five-fold CV error with an out-of-sample average score benchmark. In particular, denoting with $k(i)$ the validation fold of firm $i$, with $\hat f_{-k(i)}(\mathbf{x}_i)$ its prediction from the forest fitted on the other four folds, and with $\overline y_{-k(i)}$ the average score in those folds, we calculate the normalized cross-validation error as
\begin{equation}
\mathrm{CVE} =
\frac{\sum_{i=1}^{n}\left(y_i-\hat f_{-k(i)}(\mathbf{x}_i)\right)^2}
{\sum_{i=1}^{n}\left(y_i-\overline y_{-k(i)}\right)^2}.
\label{eq:cv_reduction}
\end{equation}
In this way, we measure the random forest's predictive gain relative to an out-of-sample benchmark that does not use information from the predictors. We use 5{,}000 firm-level bootstrap resamples to test for differences in CVE across regions. The sampling and inference procedure is detailed in \autoref{app:bootstrap}.

Finally, for each firm, we obtain the Shapley value for a given predictor by estimating how much that predictor changes the forest's predicted score when it is added to a randomly selected group of the other predictors. To this end, we use  the Monte Carlo procedure of \citet{Strumbelj2014}, which is implemented in the R package \texttt{fastshap} \citep{fastshap1}. In particular, we repeat the comparison $200$ times per predictor and average the changes in the predicted score. In each comparison, the predictors in the group use the firm's values, while the predictors outside of the group use values drawn from the completed data for firms in the same region.

\FloatBarrier

\section{Empirical results}\label{sec:results}

\raggedbottom

This section examines how the predictability of LSEG ESG scores and their associations with firm characteristics vary across regions and pillars. We first compare predictive performance in section~\ref{subsec:predictive_performance}, then examine variable-importance rankings in section~\ref{subsec:variable_importance}, and finally use Shapley values in section~\ref{subsec:shapley_contributions} to describe the direction and shape of predictor contributions to overall and pillar scores.

\subsection{Predictive performance}
\label{subsec:predictive_performance}

\begin{figure}[!htbp]
\centering
\includegraphics[width=0.95\linewidth]{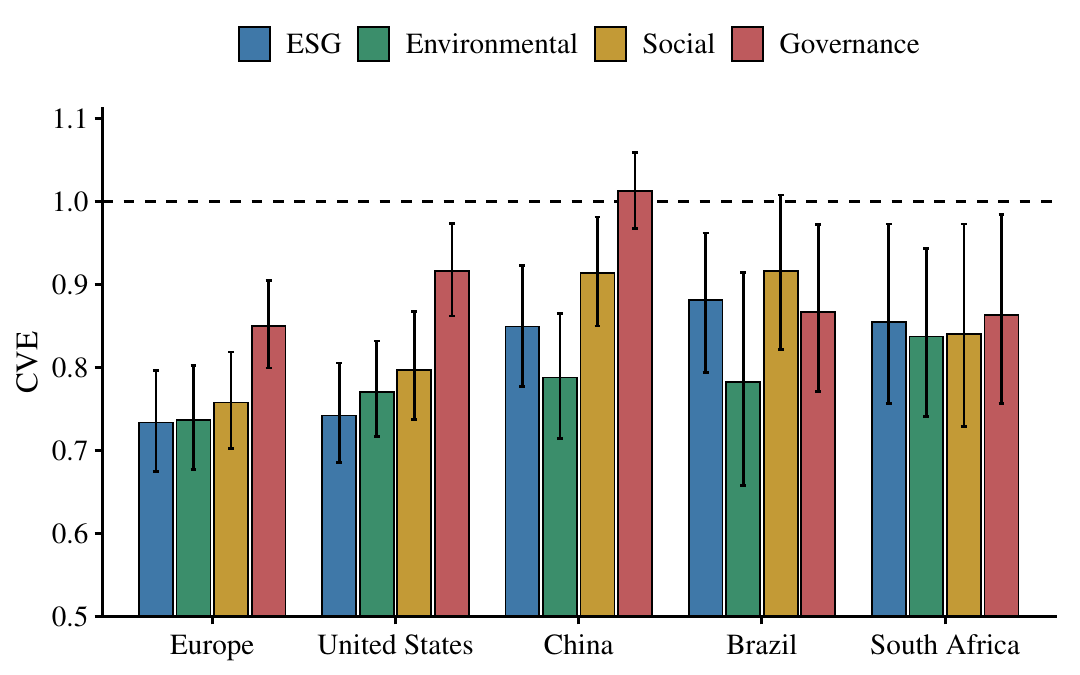}
\caption{Five-fold cross-validation error (CVE; Equation~\ref{eq:cv_reduction}), by region and score. Lower values indicate greater predictability of the score. The dashed line at $1$ is attained by a random forest that achieves the same error as a model with no predictors. Whiskers show 95\% bootstrap percentile intervals.}
\label{fig:predictive_performance}
\end{figure}

Figure~\ref{fig:predictive_performance} shows the CV error of each fitted random forest model across regions and ESG scores.
Environmental is the most predictable pillar in every region, while governance has the highest CVE in four of the five regions. In China, the random forest for predicting governance does not improve on the mean-score benchmark (CVE = 1.013).
This may reflect the type of information entering this pillar: LSEG assesses board structure and shareholder rights, which can be only partly captured by financial and market variables \citep{LSEG2024}.

Figure~\ref{fig:predictive_performance} shows some heterogeneity in predictability across regions.  This is further evaluated for significance in Table~\ref{tab:regional_predictability_differences}. Europe and the United States are the two regions with the lowest CVE for the overall ESG, Environmental and Social scores. No Europe--United States difference in CVE is significant at the 5\% level. The most significant differences in predictability are between these regions and China and Brazil, both with respect to the overall and social ESG scores.

\begin{table}[!htbp]
\centering
\caption{Observed differences in CVE of ESG and the three pillars across pairs of regions. Significance is based on a two-sided bootstrap test (\autoref{app:bootstrap}): $^{\cdot}p<0.10$, $^{*}p<0.05$, $^{**}p<0.01$, $^{***}p<0.001$.}
\label{tab:regional_predictability_differences}
{\small
\newcommand{\cvdiff}[2]{\ensuremath{#1^{\makebox[1.2em][l]{$\scriptstyle #2$}}}}
\setlength{\tabcolsep}{5pt}
\begin{tabular}{@{}lcccc@{}}
\toprule
\textbf{Regional comparison} & \textbf{ESG} & \textbf{Environmental} & \textbf{Social} & \textbf{Governance} \\
\midrule
Europe -- United States & \cvdiff{-0.008}{} & \cvdiff{-0.034}{} & \cvdiff{-0.039}{} & \cvdiff{-0.066}{\cdot} \\
Europe -- China & \cvdiff{-0.116}{*} & \cvdiff{-0.051}{} & \cvdiff{-0.156}{***} & \cvdiff{-0.163}{***} \\
Europe -- Brazil & \cvdiff{-0.148}{**} & \cvdiff{-0.046}{} & \cvdiff{-0.159}{**} & \cvdiff{-0.017}{} \\
Europe -- South Africa & \cvdiff{-0.121}{\cdot} & \cvdiff{-0.101}{\cdot} & \cvdiff{-0.082}{} & \cvdiff{-0.013}{} \\
United States -- China & \cvdiff{-0.107}{*} & \cvdiff{-0.017}{} & \cvdiff{-0.117}{*} & \cvdiff{-0.096}{**} \\
United States -- Brazil & \cvdiff{-0.139}{**} & \cvdiff{-0.012}{} & \cvdiff{-0.120}{*} & \cvdiff{+0.049}{} \\
United States -- South Africa & \cvdiff{-0.112}{\cdot} & \cvdiff{-0.067}{} & \cvdiff{-0.043}{} & \cvdiff{+0.053}{} \\
China -- Brazil & \cvdiff{-0.032}{} & \cvdiff{+0.005}{} & \cvdiff{-0.003}{} & \cvdiff{+0.145}{**} \\
China -- South Africa & \cvdiff{-0.005}{} & \cvdiff{-0.049}{} & \cvdiff{+0.074}{} & \cvdiff{+0.149}{*} \\
Brazil -- South Africa & \cvdiff{+0.027}{} & \cvdiff{-0.055}{} & \cvdiff{+0.077}{} & \cvdiff{+0.004}{} \\
\bottomrule
\end{tabular}}
\end{table}

\subsection{Variable importance}
\label{subsec:variable_importance}

\begin{figure}[!htbp]
\centering
\begin{subfigure}[t]{\linewidth}
    \centering
    \includegraphics[width=\linewidth,height=0.34\textheight,keepaspectratio]{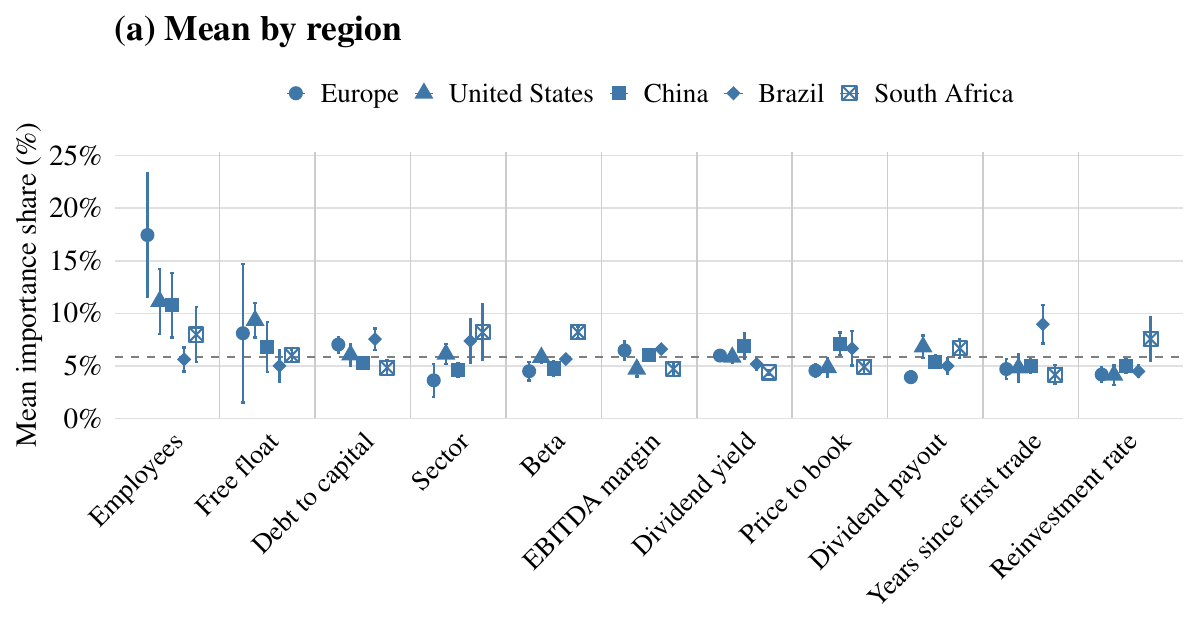}
    \phantomsubcaption
    \label{fig:importance_by_region}
\end{subfigure}

\smallskip
\begin{subfigure}[t]{\linewidth}
    \centering
    \includegraphics[width=\linewidth,height=0.34\textheight,keepaspectratio]{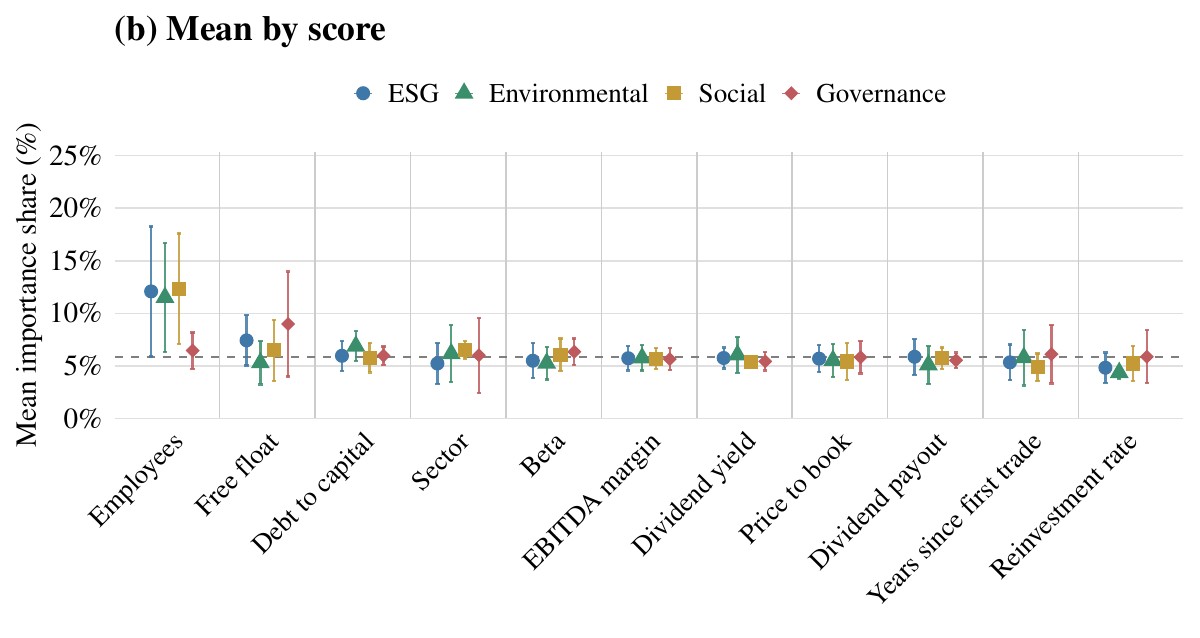}
    \phantomsubcaption
    \label{fig:importance_by_score}
\end{subfigure}
\caption{Impurity-importance shares averaged across (a) the four ESG models within each region and (b) the five regions for each score. The $11$ displayed predictors are the union of the four most important predictors in each region, based on mean importance across the four scores. Shares are normalized over all 17 predictors. Whiskers show one standard deviation across scores in (a) and across regions in (b). The dashed line marks equal allocation, $100/17=5.88\%$.}
\label{fig:importance_profiles}
\end{figure}

Figure~\ref{fig:importance_profiles} reports mean variable importance for the selected predictors across (a) the four ESG models within each region and (b) the five regions for each score. Overall, the figure shows a higher variability across regions than across scores for the same predictor. This suggests that different variables play a dominant role across regions, while the same variable has a similar relative importance across the overall and pillar scores within each region.

Firm size recurs as an important predictor across most markets, albeit with varying degrees of importance. It is particularly dominant in Europe, especially for the environmental and social pillars, while playing a limited role in Brazil across all dimensions. In general, this variable may capture differences in the organizational demands of workforce management. This is especially relevant to the social pillar, which includes measures of employee training, working conditions, and health and safety \citep{LSEG2024}. Since managing a larger workforce may require more formalized policies and coordination across business units, this variable could distinguish firms with different employment practices, which may in turn vary across regions. At the same time, consistent with \citet{Drempetic2020} and \citet{Benuzzi2025}, who show that disclosed information affects Refinitiv scores, employee count may partly serve as a proxy for the resources available for collecting and reporting sustainability information—another factor explaining the heterogeneity across markets.

Alongside firm size, the importance of other predictors differs markedly across regions: free float is important in Europe, China and the United States; years since first trade, debt to capital and sector membership are important in Brazil; price to book is important in China; and market beta, reinvestment rate and sector membership are important in South Africa.
These differences in  regional profiles may partly reflect differences in ESG disclosure practices. For example,
in Brazil, years since first trade has the highest mean importance across the four models. One possible interpretation of this is that listing history captures differences in firms' experience with capital-market disclosure requirements and in established reporting routines.

\subsection{Shapley contributions}
\label{subsec:shapley_contributions}

\begin{figure}[!htbp]
\centering
\includegraphics[
  width=\linewidth,
  height=0.70\textheight,
  keepaspectratio
]{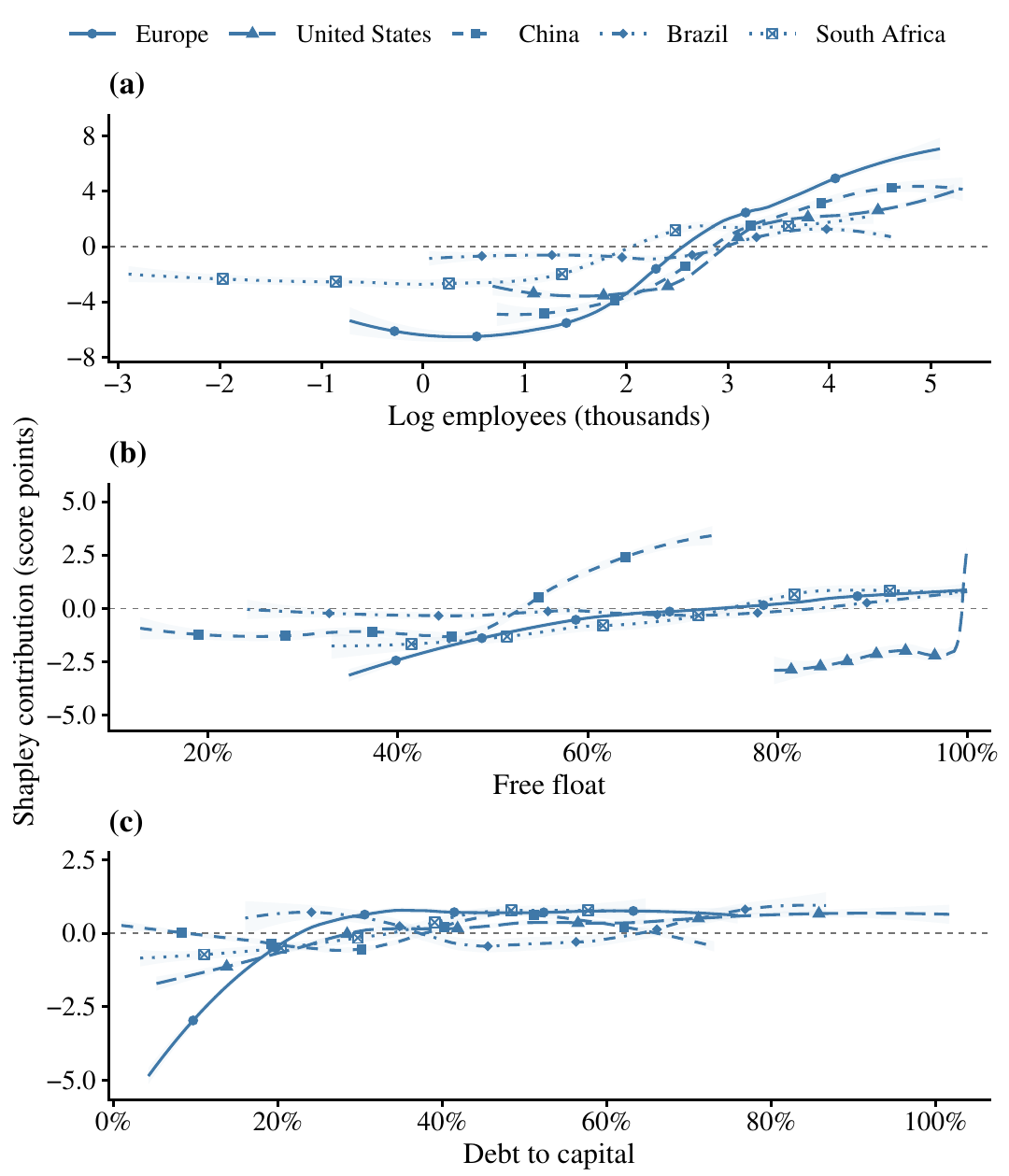}
\caption{Regional Shapley contributions to overall ESG score prediction for (a) number of employees, (b) free float and (c) debt to capital. Employee count is plotted on a log scale. Lines are LOESS smooths across the Shapley values for each firm, with different symbols identifying each region. Shaded areas show pointwise 95\% confidence bands.
}
\label{fig:shap_continuous}
\end{figure}

\begin{figure}[!htbp]
\centering
\includegraphics[width=\linewidth,height=0.70\textheight,keepaspectratio]{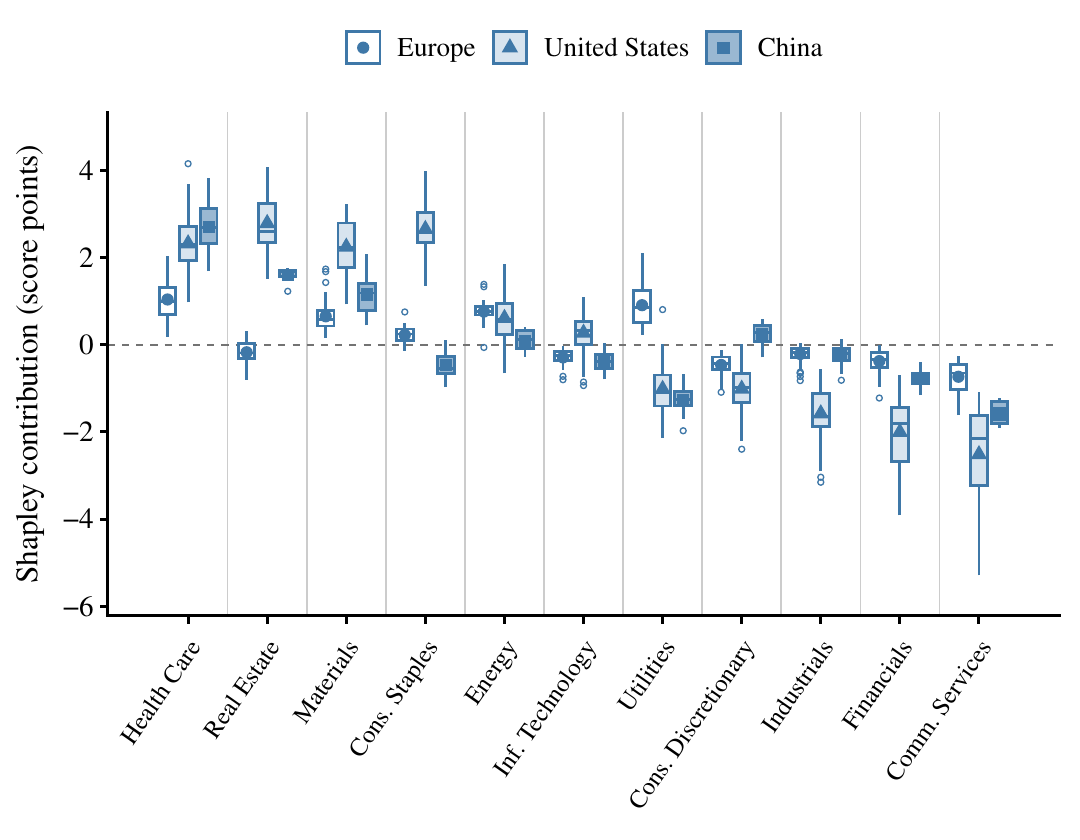}
\caption{Distribution of Shapley contributions of sector membership to predicted ESG scores in Europe, the United States and China. Boxes show medians and interquartile ranges; whiskers use the 1.5 interquartile range rule. Filled circles, triangles and squares mark means for Europe, the United States and China, respectively. Sectors are ordered by their pooled mean contribution across the three regions.}
\label{fig:shap_sector}

\end{figure}

We now  study more closely how each predictor contributes to the overall ESG score prediction. In particular, we consider Shapley values, which express these contributions in score points: a positive value for one firm raises the prediction relative to the regional model's average prediction, while a negative value lowers it. We visualize Shapley dependence plots for four of the top predictors identified by the previous analysis, namely number of employees (Figure~\ref{fig:shap_continuous}a), free float (Figure~\ref{fig:shap_continuous}b), debt to capital (Figure~\ref{fig:shap_continuous}c) and the categorical variable sector membership (Figure~\ref{fig:shap_sector}).

Figure~\ref{fig:shap_continuous}a shows how the number of employees has a broadly shared pattern across regions. Its contribution to prediction generally increases with firm size, moving from negative values for smaller firms to positive values for larger firms. The European profile shows the largest variation, whereas the Brazilian profile changes comparatively little, as already identified from Figure~\ref{fig:importance_profiles}a.

The free-float profiles reveal marked regional differences (Figure~\ref{fig:shap_continuous}(b)). At 90\% free float, the smoothed Shapley contribution is approximately $-2.2$ score points in the United States, compared with $0.6$ in Europe, $0.3$ in Brazil and $0.9$ in South Africa. The contributions generally increase in Europe, China and South Africa, while the Brazilian profile remains comparatively flat. In the United States, the contributions are negative over most of the displayed range and rise sharply near 100\% free float, where most of the observations are concentrated. The increasing profiles may partly reflect disclosure incentives associated with dispersed ownership. This mechanism is discussed also by \citet{Chowdhury2023}. However, in their study, they do not include free float among their predictors nor conduct an analysis across markets.

Debt to capital reveals strong differences in the shape of the regional profiles (Figure~\ref{fig:shap_continuous}c). In Europe, the contributions rise sharply from low debt-to-capital levels and then level off at positive values. The United States shows a more gradual increase, while South Africa also moves from negative to positive contributions before reaching a plateau. China has a non-monotonic profile, and Brazil displays a U-shaped pattern, with negative contributions at intermediate levels and positive contributions towards both ends of its observed range. These nonlinear profiles may partly reflect the tension between sustainability commitments and financial health discussed by \citet{DAmato2021} for debt-to-assets ratios.

Sector membership produces both shared and divergent patterns across Europe, the United States and China (Figure~\ref{fig:shap_sector}). Health Care and Materials have positive mean contributions in all three regions, whereas Communication Services, Financials, and Industrials have negative means. Utilities shows a clear regional contrast: its mean contribution is positive in Europe (0.91 score points) and negative in the United States (-1.02) and China (-1.26). Consumer Staples also differs across regions, with positive mean contributions in Europe (0.23) and the United States (2.65), but a negative mean in China (-0.47).

The positive contributions for Materials may partly reflect regulatory incentives for covered firms to strengthen environmental management and disclosure. Examples include the 2023 EU ETS reform, expanded US toxic-release reporting requirements and China's environmental disclosure framework effective since 2022 \citep{EUETS2023,EPATRI2022,MEE2022Disclosure}.

The regional differences for Utilities and Consumer Staples may also reflect differences in the mix of activities within broad sectors across regions. For example, our Utilities sample includes American Water Works, a US water and wastewater provider, and Huaneng Power International, a Chinese electricity generator. Within Consumer Staples, US warehouse retailer Costco contrasts with Chinese liquor producer Kweichow Moutai. Both the fitted models and the Shapley background distributions are region-specific, so these contributions cannot be interpreted as sector premiums that transfer unchanged across markets. Our analysis does not identify the mechanisms behind these patterns.

\begin{figure}[!htbp]
\centering
\includegraphics[
    width=\linewidth,
    height=0.70\textheight,
    keepaspectratio
]{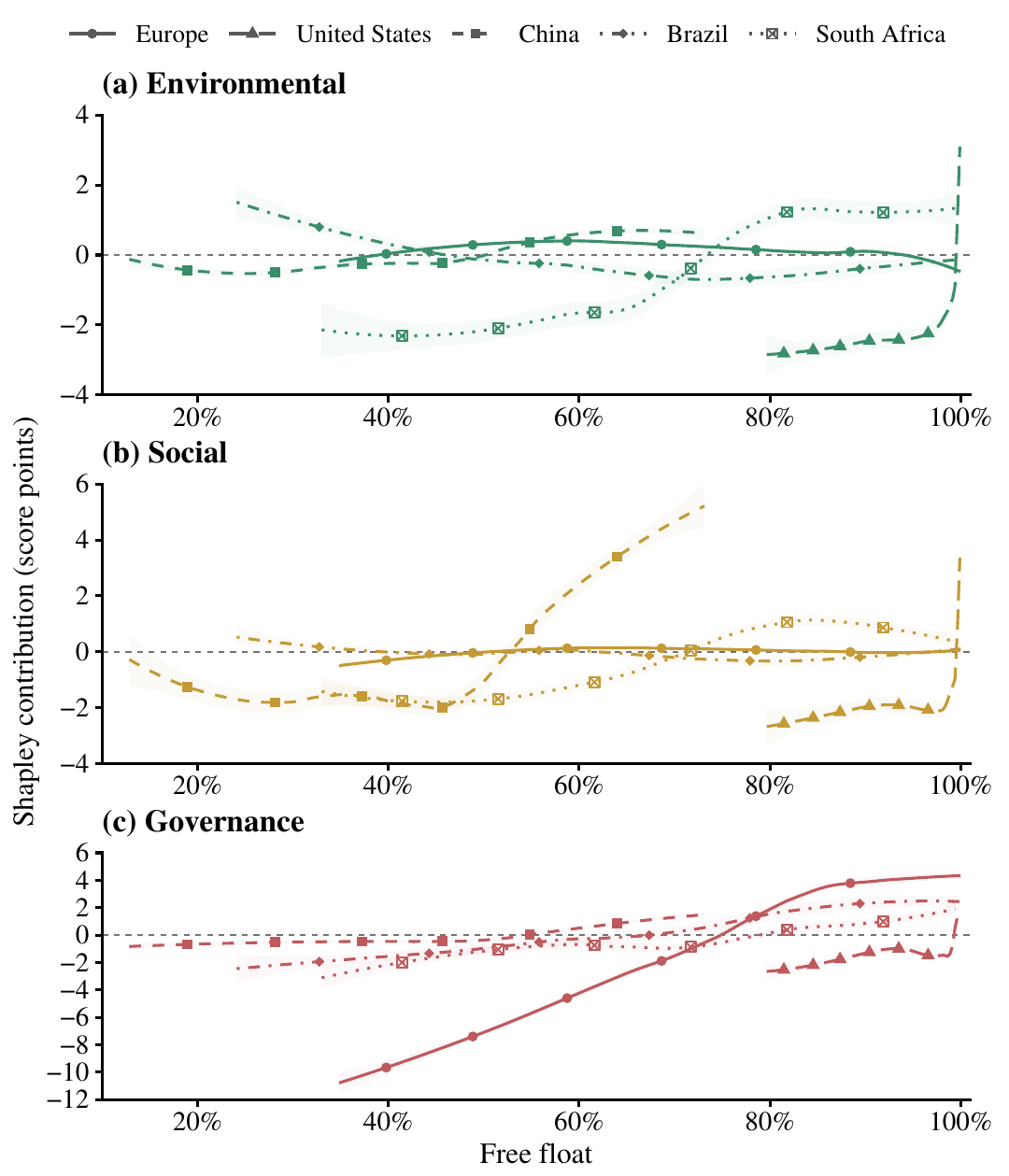}
\caption{Regional Shapley contributions of free float to the prediction of (a) environmental, (b) social and (c) governance scores. Lines are LOESS smooths, with symbols identifying the different regions. Shaded areas show pointwise 95\% confidence bands. 
}
\label{fig:shap_free_float_pillars}
\end{figure}

A useful comparison across pillars is provided by the free-float profiles (Figure~\ref{fig:shap_free_float_pillars}). In Europe, contributions remain close to zero for the environmental and social pillars, whereas governance shows a pronounced increase from negative to positive values. In Brazil, the environmental contributions generally decline, the social contributions vary little and the governance contributions increase, alongside the relatively flat ESG profile in Figure~\ref{fig:shap_continuous}b. In the United States, contributions generally increase across all three pillars, with a sharp rise towards the upper end of the observed free-float range.

For example, the European profiles highlight why the pillars should be examined separately: the predictive association of free float is concentrated in governance. An increasing contribution to the overall ESG prediction therefore does not necessarily indicate comparable associations with environmental and social ratings.

Taken together, the results show that geographical context is central to the predictability of LSEG scores. Regional differences extend beyond the relative importance of predictors to the direction and shape of their contributions. Differences in predictability and contribution profiles across pillars further suggest that overall ESG and its components should be examined separately within each regional context.

\section{Conclusions}
\label{sec:conclusions}

This paper examines how well ESG scores can be predicted from standard firm characteristics, and how these predictive relationships differ across markets. Using a cross-sectional sample of 1{,}637 firms from five major equity indices, we estimate random forest models for each score and region from a number of common financial, market and sector predictors. Cross-validation, variable-importance rankings and Shapley values are used to compare predictive performance across regions and pillars and to interpret the fitted relationships.

The random forests reduce cross-validated squared error relative to a mean-score benchmark in $19$ out of the $20$ models, with an average reduction of $16.4\%$ across models. Environmental is the most predictable pillar in every region, whereas governance is the least predictable on average and in four of the five regions. Firm characteristics are generally most predictive of scores in Europe and the United States, particularly compared to China and Brazil.

Although the E, S and G pillars measure different aspects of sustainability, our findings show that predictor rankings are more similar across scores within a market than across markets for the same score. 
Shapley profiles also reveal regional differences in the direction and shape of predictor contributions. While the contribution of employee count generally increases with firm size, the contributions of free float, debt to capital and sector membership show greater regional variation. Marked differences are also observed across pillars for free float. These findings highlight the importance of considering both the market and the pillar when interpreting how firm characteristics relate to ESG scores.

Overall, our findings extend the financial-information approach of \citet{DAmato2021,DAmato2022} through a common comparison covering five markets, including Brazil and South Africa, and all four scores. By restricting the inputs to non-ESG firm observables, our analysis complements studies that incorporate prior ratings or granular ESG indicators \citep{Chowdhury2023,Cini2025,DelVitto2023}. The main  contribution of this paper is an evaluation of what can be learned from a common external information set and how the resulting predictive structures differ across markets and pillars.

The findings are based on one cross-sectional snapshot, five major equity indices and one data provider. 
Longitudinal data will allow an assessment of whether the predictive relationships persist across periods and changes in scoring methodologies. Comparisons across providers and broader firm samples could further determine how much of the regional variation depends on rating methodologies and sample composition. Finally, adding direct measures of disclosure practices and governance arrangements, alongside institutional characteristics, could help investigate the mechanisms behind the regional patterns. 

\FloatBarrier

\section*{Funding Information}

This research received no specific grant from any funding agency in the public, commercial, or not-for-profit sectors.

\section*{Competing Interests}

The authors declare no competing interests.

\section*{Author Contributions}

Software: Alessandro Fulci;
Formal analysis: Alessandro Fulci;
Writing -- original draft: Alessandro Fulci;
Writing -- review \& editing: Alessandro Fulci and Veronica Vinciotti;
Supervision: Veronica Vinciotti.

\section*{Data and code availability}
The data supporting the findings of this study were obtained from LSEG Workspace and are not publicly available because of licensing restrictions. The replication code, aggregate results and figure-generation scripts have been deposited in Harvard Dataverse at \url{https://doi.org/10.7910/DVN/RYBOAB}.

\FloatBarrier

\newpage
\FloatBarrier

\begin{appendices}

\section{Descriptive Statistics}
\label{app:desc}
\begin{table}[htp]
\centering
\footnotesize
\setlength{\tabcolsep}{5pt}
\renewcommand{\arraystretch}{1.2}
\begin{tabular}{@{} l l c c c c c c @{}}
\toprule
\textbf{Region} & \textbf{Metric} & \textbf{Obs.} & \textbf{Mean} & \textbf{Median} & \textbf{Std. Dev.} & \textbf{Skewness} & \textbf{Kurtosis} \\
\midrule
\multirow{4}{*}{Combined Sample}
 & ESG           & \multirow{4}{*}{1637} & 63.9 & 66.0 & 15.4 & -0.77 & 3.50 \\
 & Environmental &                       & 62.6 & 66.0 & 20.9 & -0.62 & 2.84 \\
 & Governance    &                       & 61.5 & 64.5 & 20.4 & -0.52 & 2.46 \\
 & Social        &                       & 65.9 & 69.3 & 18.6 & -0.78 & 3.31 \\
\cmidrule(l){2-8}
\multirow{4}{*}{EU}
 & ESG           & \multirow{4}{*}{598} & 69.1 & 72.0 & 13.5 & -0.92 & 4.26 \\
 & Environmental &                      & 68.1 & 71.1 & 19.6 & -0.78 & 3.18 \\
 & Governance    &                      & 65.6 & 68.1 & 18.6 & -0.71 & 2.95 \\
 & Social        &                      & 72.1 & 75.6 & 16.0 & -1.01 & 4.16 \\
\cmidrule(l){2-8}
\multirow{4}{*}{US}
 & ESG           & \multirow{4}{*}{503} & 65.6 & 67.6 & 13.3 & -0.87 & 3.65 \\
 & Environmental &                      & 61.1 & 64.3 & 19.9 & -0.64 & 2.88 \\
 & Governance    &                      & 64.5 & 67.1 & 19.4 & -0.67 & 2.79 \\
 & Social        &                      & 68.5 & 70.5 & 15.2 & -0.72 & 3.29 \\
\cmidrule(l){2-8}
\multirow{4}{*}{China}
 & ESG           & \multirow{4}{*}{297} & 55.9 & 57.3 & 15.1 & -0.30 & 2.70 \\
 & Environmental &                      & 59.9 & 61.9 & 20.2 & -0.52 & 2.76 \\
 & Governance    &                      & 55.0 & 56.4 & 20.2 & -0.21 & 2.06 \\
 & Social        &                      & 53.5 & 53.8 & 20.1 & -0.14 & 2.44 \\
\cmidrule(l){2-8}
\multirow{4}{*}{Brazil}
 & ESG           & \multirow{4}{*}{128} & 56.2 & 56.9 & 19.0 & -0.50 & 2.82 \\
 & Environmental &                      & 56.3 & 60.5 & 24.6 & -0.41 & 2.33 \\
 & Governance    &                      & 50.4 & 50.7 & 21.9 & -0.01 & 2.16 \\
 & Social        &                      & 59.8 & 60.2 & 20.9 & -0.69 & 3.19 \\
\cmidrule(l){2-8}
\multirow{4}{*}{South Africa}
 & ESG           & \multirow{4}{*}{111} & 57.6 & 60.3 & 16.1 & -0.76 & 3.67 \\
 & Environmental &                      & 54.2 & 58.0 & 21.6 & -0.31 & 2.30 \\
 & Governance    &                      & 55.9 & 56.8 & 21.9 & -0.17 & 2.13 \\
 & Social        &                      & 60.9 & 61.6 & 19.2 & -0.70 & 3.31 \\
\bottomrule
\end{tabular}
\caption{Descriptive statistics for LSEG ESG, Environmental, Social, and Governance scores. The table reports key distributional moments for the combined sample and for each of the five constituent geographic regions.}
\label{tab:desc_stats}
\end{table}

\newpage
\FloatBarrier
\section{Variable Definitions}
\label{app:variables}

\begin{table}[!htbp]
\centering
\small
\begin{tabularx}{\textwidth}{@{} l X @{}}
\toprule
\textbf{Variable} & \textbf{Description} \\
\midrule
GICS Sector Name & Company’s primary GICS sector (Information Technology, Health Care, Consumer Discretionary, Consumer Staples, Communication Services, Real Estate, Materials, Industrials, Financials, Utilities, Energy). \\
\midrule
EBITDA Margin & EBITDA as a percentage of total operating revenue. \\
\midrule
Pretax ROA & Pre-tax income earned per unit of average total assets. \\
\midrule
Current Ratio & Current assets relative to current liabilities. \\
\midrule
Dividend Yield & Annualized cash dividends relative to price (uses the most recent dividend; for ex-US/CA uses the latest 12-month dividends). \\
\midrule
Dividend Payout Ratio & Share of earnings paid out as common dividends. \\
\midrule
Reinvestment Rate & Portion of earnings retained within common shareholders’ equity. \\
\midrule
Asset Turnover & Revenue generated per unit of average total assets. \\
\midrule
Free Float & Portion of shares freely tradable in the market. \\
\midrule
Num. of Employees & Number of workers employed by the company. \\
\midrule
Debt to Capital Ratio & Share of capital structure funded by total debt. \\
\midrule
Interest Coverage Ratio & EBIT divided by interest expense. \\
\midrule
Price-to-Earnings Ratio & Share price relative to diluted EPS excluding extraordinary items. \\
\midrule
Price to Book Value per Share & Share price relative to book value per share. \\
\midrule
Beta (5 Year) & Five-year monthly beta from a regression vs. the market. \\
\midrule
Volatility (20 Days) & Annualized price volatility from the last 20 daily returns. \\
\midrule
Years Since First Trade & Years from the first recorded trade to 2025, calculated as 2025 minus the year of the first trade date. \\
\bottomrule
\end{tabularx}
\caption{Definitions of the 17 common predictors used in the regional models. Source fields follow LSEG Workspace definitions; years since first trade is derived from the first trade date.}
\end{table}

\newpage
\FloatBarrier
\section{Bootstrap  test on CV error}
\label{app:bootstrap}

Consider one of the ESG scores and one of the regions. In this section, we describe a bootstrap procedure to construct a confidence interval for the CV error of the corresponding random forest model predictions. The unit of resampling is the firm. 
We generate $B_{\mathrm{boot}}=5{,}000$ replicates. In each replicate, we draw $n_r$ firms with replacement in each region $r$, preserving the original sample size in that region. The same sampled firms are used for ESG and all three pillar scores, preserving their within-firm dependence. Let $I_r^{(b)}$ denote the sampled firm indices in replicate $b$ of region $r$. We then calculate the CV error in Equation~\ref{eq:cv_reduction} for this bootstrap sample as
\begin{equation}
CVE_{r}^{(b)}
=\frac{\sum_{i\in I_r^{(b)}}\left(y_i-\hat f_{-k(i)}(\mathbf{x}_i)\right)^2}
{\sum_{i\in I_r^{(b)}}\left(y_i-\overline y_{-k(i)}\right)^2}.
\label{eq:bootstrap_reduction}
\end{equation}
The 95\% confidence interval for the CV error in region $r$ is then given by the 2.5th and 97.5th percentiles of the bootstrapped errors $CVE_{r}^{(b)}$, for $b=1,\ldots,B_{\mathrm{boot}}$.

The same procedure can be used to test whether the CVEs of two regions are significantly different. Consider then two regions $a$ and $c$. Let $\widehat\Delta_{ac}= CVE_{a}-CVE_{c}$ be the observed difference in CV errors between these two regions. Let $\widehat \Delta_{ac}^{(b)}=CVE_{a}^{(b)}-CVE_{c}^{(b)}$ be the corresponding difference in the bootstrap replicate $b$. For the two-sided test of 
\[H_0: \Delta_{ac}=0,\] 
we follow \cite{HallWilson1991}
and calculate the approximate bootstrap p-value as
\begin{equation}
p_{ac}=\frac{1}{B_{\mathrm{boot}}}\sum_{b=1}^{B_{\mathrm{boot}}}
\mathbf{1}\!\left\{
\left|\widehat\Delta_{ac}^{(b)}-\widehat \Delta_{ac}\right|
\geq\left|\widehat \Delta_{ac}\right|
\right\}.
\label{eq:bootstrap_pvalue}
\end{equation}
The usual star symbols are used to indicate the associated level of significance.

\end{appendices}
\end{document}